\documentclass[%
reprint,
 amsmath,amssymb,
 aps,
pra,
]{revtex4-2}

\usepackage{graphicx}
\usepackage{dcolumn}
\usepackage{bm}
\usepackage{hyperref}

\begin{document}

\preprint{APS/123-QED}

\title{Propagation of few-cycle spatiotemporal optical vortices}% Force line breaks with \\

\author{Miguel A. Porras}
 \affiliation{Complex Systems Group, ETSIME, Universidad Politécnica de Madrid, Ríos Rosas 21, 28003 Madrid, Spain}

\begin{abstract}
As the generation of spatiotemporal optical vortices (STOVs) pushes into the few-cycle regime, understanding their propagation dynamics becomes essential for ultrafast applications. We derive analytical expressions governing the free-space propagation of broadband, few-cycle STOVs of any topological charge and dual tilted Hermite-lobed (THL) fields. Unlike quasimonochromatic models, our formulation accounts for pulse-front curvature and reveals pronounced spatiotemporal couplings, including symmetry breaking upon propagation, axial red/blue shifts, and competing transverse chirps and peripheral redshifts. As a result, the well-known STOV/THL double duality is lost.
\end{abstract}

\maketitle

The generation of spatiotemporal optical vortices (STOVs) is following the same route already traveled by spatial vortices: reaching the few-cycle regime. Starting from hundreds of femtoseconds \cite{Hancok2019,Chong2020,Gui2021} and progressing below one hundred femtoseconds \cite{Gui2022,Hancok2021}, the shortest reported duration is about 20 fs \cite{Gadeyne2026}, which amounts to about 7 optical cycles, using traditional $4f$ pulse shapers, and approaching the shortest purely spatial vortices of about 2 cycles \cite{Yamane2012}. In high-order harmonic generation, the formation of an isolated, extreme ultraviolet STOV of 290 as, about 4 cycles, has been predicted \cite{Rodrigo2025}. With alternative devices of STOV generation durations are at the picosecond scale \cite{Huang2022,Huang2023}. On the theoretical side, the description of STOV propagation relies on numerical methods or analytical expressions, all of them based on the quasi-monochromatic, narrowband approximation \cite{Bekshaev2024,porras2023propagation,Porras_nano_2025,Porras_PRA_2024,porras2024clarification}, an approximation that breaks down in the few-cycle regime. The only exception is Ref.~\cite{Vo2024}, which describes STOV fields with unit topological charge (TC) and arbitrarily short durations that satisfy Maxwell's equations, but whose connection to standard generation methods is not explored.

Here, we derive closed-form expressions for the paraxial free-space propagation of broadband, few-cycle STOVs and their dual tilted-Hermite-lobed (THL) fields, of arbitrary TC and pulse shape. They naturally incorporate pulse-front curvature, and reveal spatial-chirp-induced transverse symmetry breaking, axial red/blue shifts, peripheral red shift, and the breakdown of the narrowband STOV/THL double duality \cite{Porras_nano_2025,Gadeyne2026}.

\begin{figure*}[t]
\includegraphics[height=0.41\linewidth]{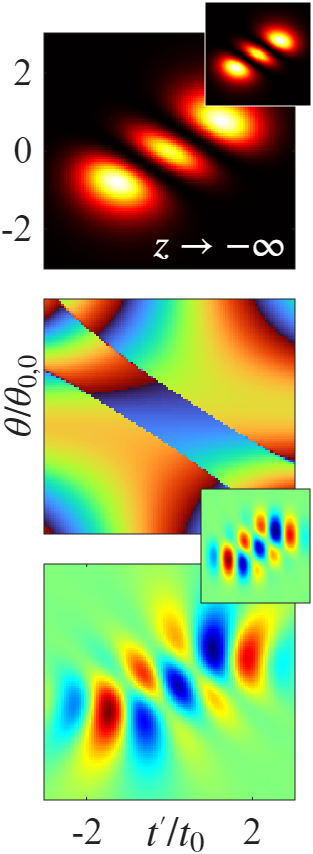}
\includegraphics[height=0.41\linewidth]{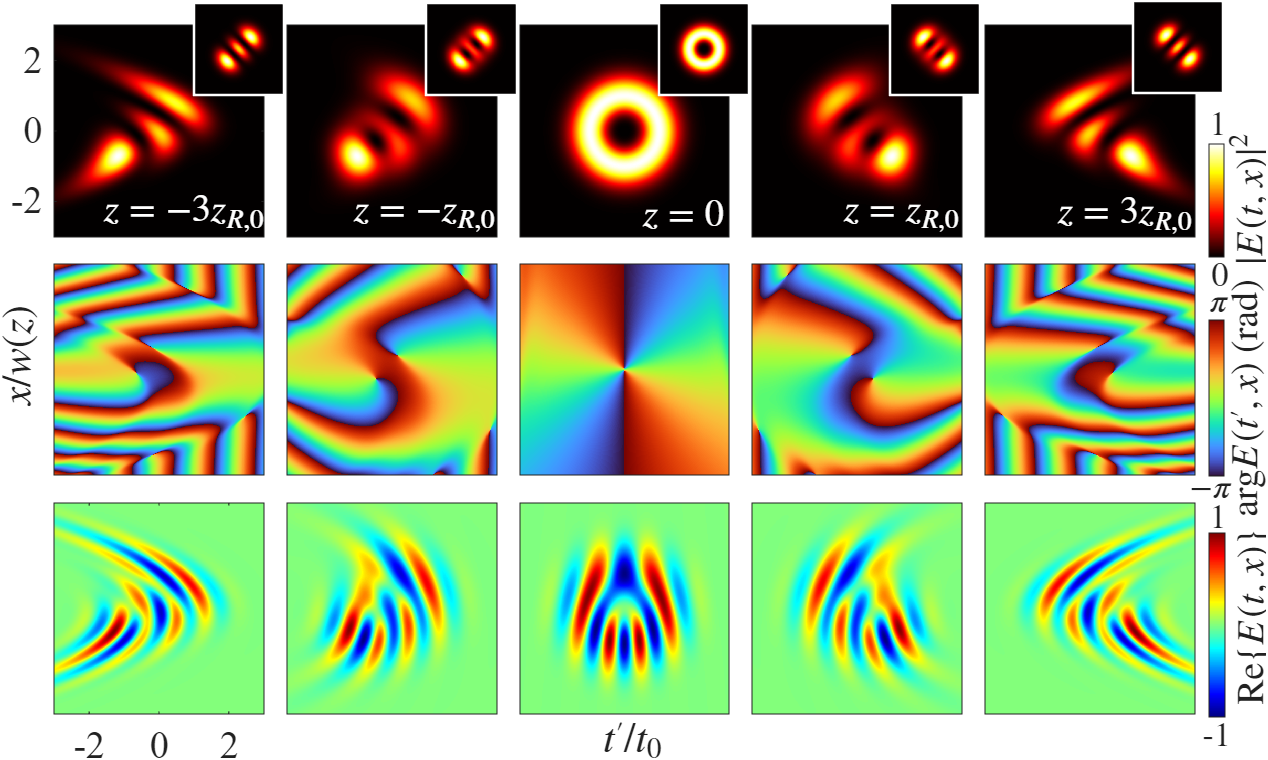}
\includegraphics[height=0.41\linewidth]{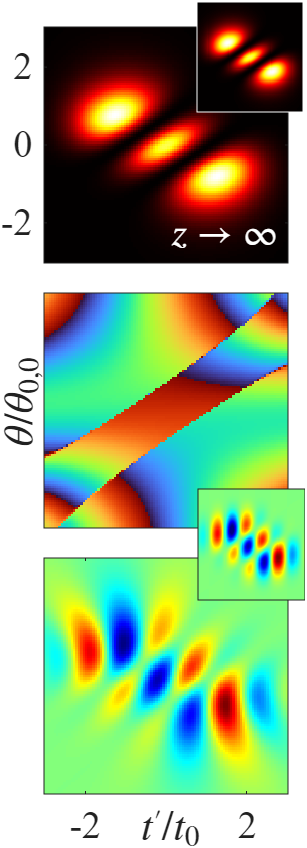}
\caption{\label{fig:fig1} {\bf Spatiotemporal propagation dynamics} of a single-cycle elliptical STOV of TC +2 with a Gaussian spectrum $\hat{p}(\omega) \propto \exp[-t_0^2(\omega-\omega_0)^2/4]$, where $t_0 = \text{FWHM}/\sqrt{2\ln 2}$ and $\text{FWHM} = 2\pi/\omega_0$ is the intensity full width at half maximum (truncation at $\omega = 0$ produces negligible effects). The central five columns show the near field ($z = -3z_{R,0}, -z_{R,0}, 0, z_{R,0}, 3z_{R,0}$), flanked by the incoming ($z \to -\infty$, left) and outgoing ($z \to +\infty$, right) far fields. Top row: normalized intensity $|E(t',x)|^2$, with upper-right insets displaying the symmetric quasi-monochromatic predictions ($\omega\simeq \omega_0$, $z_R \simeq z_{R,0}$). Middle row: carrier-demodulated envelope phase $\arg[E(t',x)e^{i\omega_0 t'}]$. Bottom row: normalized real electric field $\text{Re}\{E(t',x)\}$.}
\end{figure*}

We consider an ultrashort light wave packet propagating in free space along the $z$ axis. At a transverse plane $z=0$, its complex analytic signal representation and its corresponding spectrum are related by the Fourier transform pair
\begin{align}\label{eq:E_Fourier}
E(t',\mathbf{x}_\perp) &= \frac{1}{\pi}\int_0^\infty \hat E(\omega, \mathbf{x}_\perp)e^{-i\omega t'}\,d\omega, \\
\hat E(\omega,\mathbf{x}_\perp) &= \frac{1}{2}\int_{-\infty}^\infty E(t', \mathbf{x}_\perp)e^{i\omega t'}\,dt',
\end{align}
where $\mathbf{x}_\perp =(x,y)$ and $t'=t-z/c$ is the local time. Assuming spatial factorization, paraxial propagation of the $x$-dependent field component is governed by the Fresnel diffraction integral
\begin{equation}\label{eq:Fresnel}
\hat E(\omega,x,z) = \sqrt{\frac{\omega}{2\pi i c z}}\int_{-\infty}^\infty \hat E(\omega,x')e^{\frac{i\omega}{2cz}(x-x')^2}\,dx'.
\end{equation}
A STOV at $z=0$ is described by
\begin{equation}\label{eq:STOV}
E(t',x) = e^{-\frac{x^2}{x_0^2}}\left(\frac{t'}{t_0} \mp i\frac{x}{x_0}\right)^\ell p(t'),
\end{equation}
Although our calculations hold for any arbitrary $p(t')$ (with only positive frequencies), it is chosen such that (\ref{eq:STOV}) has a physically meaningful carrier frequency, $\omega_0$, and envelope, the modulus and argument of the latter providing physically meaningful amplitude and phase of the oscillations. This is the case with pulses comprising at least one carrier oscillation within its full-width-at-half maximum (FWHM) duration, i.e., down to the single-cycle limit \cite{Brabec1997}. Then, the prefactor in (\ref{eq:STOV}) represents a spatiotemporal phase singularity of TC $\pm \ell$, measuring the number of $2\pi$ phase windings around the phase singularity, which manifests in the real field as a wavefront dislocation of order $\pm \ell$. The duration $t_0$ and width $x_0$ determine the vortex core ellipticity $\gamma=ct_0/x_0$. If $p(t')$ is taken Gaussian-like enveloped oscillations of duration $t_0$, the cycle-averaged intensity of the entire structure is elliptical. The central panel of Fig.~\ref{fig:fig1} ($z=0$) shows the cycle-averaged intensity, singular phase and dislocated real field in the extreme case of a single-cycle elliptical STOV of TC $+2$. 

\begin{figure*}[t]
\includegraphics[height=0.275\linewidth]{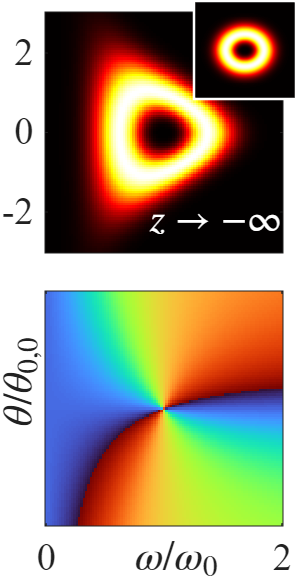}
\includegraphics[height=0.275\linewidth]{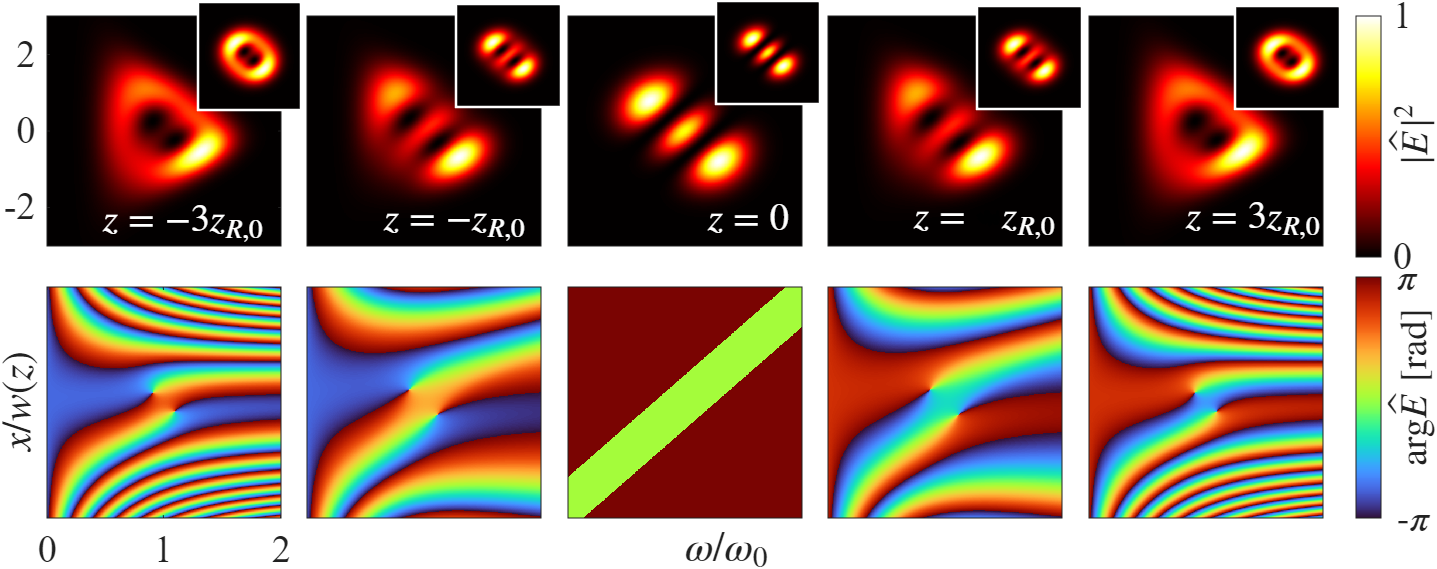}
\includegraphics[height=0.275\linewidth]{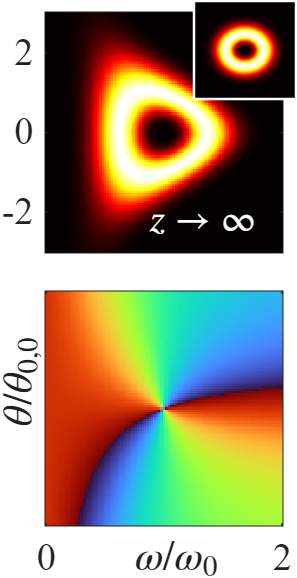}
\caption{\label{fig:fig2} {\bf Spatiospectral propagation dynamics} of the same single-cycle STOV as in Fig.~\ref{fig:fig1} across the identical propagation planes from $z \to -\infty$ (left) to $z \to +\infty$ (right). Top row: normalized spectral density $|\hat{E}(\omega,x)|^2$, with upper-right insets showing the quasimonochromatic approximation ($\omega\simeq\omega_0$, $z_R \simeq z_{R,0}$). Bottom row: spectral phase $\arg\hat{E}(\omega,x)$.}
\end{figure*}

The corresponding spatiospectrum yields
\begin{equation}\label{eq:STOV2}
\hat E(\omega,x) = e^{-\frac{x^2}{x_0^2}}\left(-i\frac{\partial_\omega}{t_0} \mp i\frac{x}{x_0}\right)^\ell \hat p(\omega).
\end{equation}
As in the central panel of Fig.~\ref{fig:fig2} ($z=0$), the spectral density shows $\ell+1$ tilted lobes associated with $\ell$ spectral phase $\pi$-steps.

Substituting \eqref{eq:STOV2} into the Fresnel integral~\eqref{eq:Fresnel} and expanding the binomial term yields a sum of $\ell+1$ integrals with powers of $x'$ multiplied by exponentials involving $x'$ and $x'^2$. Completing the square in the exponentials, performing each integral via integral in 3.462.4 in~\cite{Gradshteyn2007} leads to a sum of Hermite polynomials. Applying the Hermite addition theorem (8.958.1 in~\cite{Gradshteyn2007}) to resum this series, we obtain the closed-form expression for the propagated spatiospectrum
\begin{align}\label{eq:propagated_spect}
\hat E(\omega,x,z) &= \sqrt{\frac{-iz_R(\omega)}{q(\omega)}} e^{\frac{i\omega x^2}{2cq(\omega)}}\sqrt{\frac{z}{q(\omega)}}^{\,\ell} \nonumber\\
&\times \frac{1}{2^\ell} H_\ell\left[\sqrt{\frac{q(\omega)}{z}}\left(-i\frac{\partial_\omega}{t_0}\mp \frac{z_R(\omega)}{q(\omega)}\frac{x}{x_0}\right)\right]\hat p(\omega),
\end{align}
where $z_R(\omega)= \omega x_0^2/(2c)$ is the frequency-dependent Rayleigh range, and $q(\omega) = z - iz_R(\omega)$ is the complex beam parameter. Equation (\ref{eq:propagated_spect}) is our first main result, providing the paraxial propagation of STOVs in the broadband, few-cycle regime. Previous propagation formulas in the qausi-monochromatic approximation for narrowband, many-cycle STOVs \cite{porras2023propagation,Porras_nano_2025} are recovered by setting $\omega\simeq \omega_0$, $z_R(\omega)\simeq  z_{R,0}=\omega_0 x_0^2/(2c)$ and $q(\omega)\simeq z-iz_{R,0}$. The time-domain field~\eqref{eq:E_Fourier} is then directly recovered from \eqref{eq:propagated_spect} via the substitutions $\omega\rightarrow \omega_0$, $-i\partial_\omega \rightarrow t'$, and $\hat p(\omega)\rightarrow p(t')$ [e.g., $p(t') = f(t')e^{-i\omega_0 t'}$ for a slowly varying envelope $f(t')$]. For few-cycle STOVs, however, the dependence on frequency of $z_R$ and $q$ must be retained, requiring in general a numerical inverse Fourier transform via \eqref{eq:E_Fourier}.

\begin{figure}
\includegraphics[width=8.4cm]{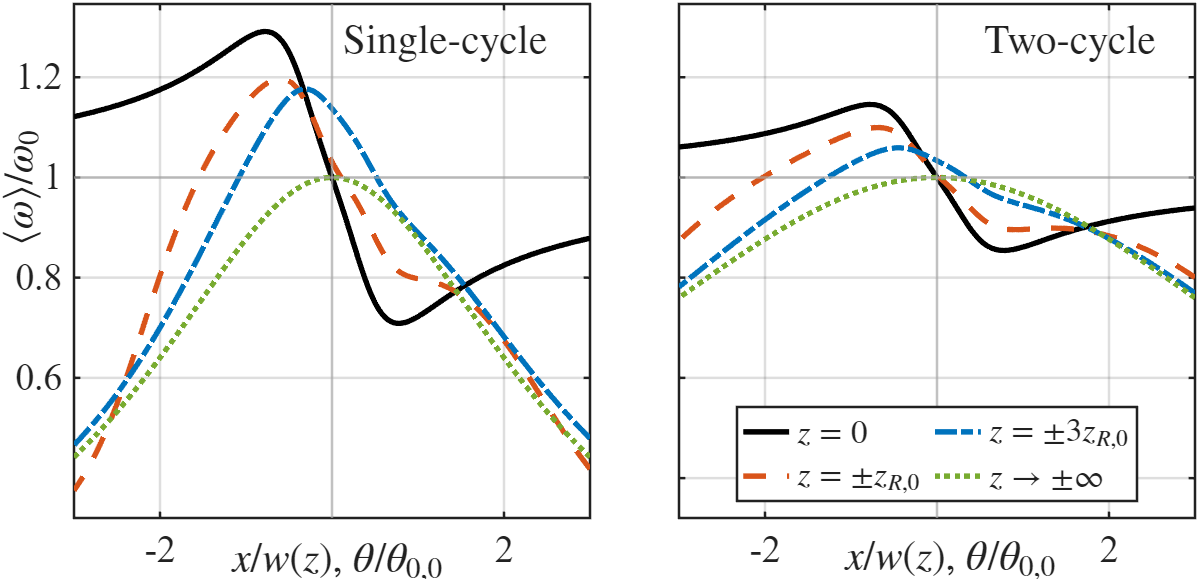}
\caption{\label{fig:fig3}{Normalized local mean frequency $\langle\omega\rangle =\int_0^\infty |\hat E|^2 \omega d\omega$ versus the normalized transverse coordinate $x/w(z)$ at different propagation distances  or $\theta/\theta_{0}$ at the far field for (left) the single-cycle STOV of Figs. \ref{fig:fig1} and \ref{fig:fig2} and (right) a two-cycle ($t_0 = 4.27\text{ fs}$) STOV with  TC $+2$.}}
\end{figure}

Figures~\ref{fig:fig1} and \ref{fig:fig2} illustrate the spatiotemporal and spatiospectral propagation dynamics of the single-cycle elliptical STOV of TC $+2$ from the incoming far field, across the waist up to the outgoing far field. In the five central columns the transversal distance is rescaled to the Gaussian width $w(z)=x_0(1+z^2/z^2_{R,0})^{1/2}$ to remove normal diffraction spreading. The predictions of the quasi-monochromatic approximation are shown in the insets when the comparison is relevant. Spatial chirp in the form of a redshift towards positive $x$ (negative $x$ for negative TC) is inherent to STOVs, and becomes strongly enhanced for few-cycle STOVs, as seen in the real field at $z=0$. Figure \ref{fig:fig3} shows this spatial chirp (black curves), and how it diminishes from single- to two-cycle STOVs, etc. Given that $z_R(\omega) \propto \omega$, lower-frequency components at positive $x$ diffract faster than lower-frequency components at negative $x$, which breaks the symmetry of the tilted lobes appearing on propagation in spatiotemporal domain, and of the disappearing lobes in spatiospectral domain ($z=\pm z_{R,0}$). Our model inherently accounts for pulse front curvature, as observed in Fig. \ref{fig:fig1} ($z=\pm 3 z_{R,0}$), which is absent in quasi-monochromatic models \cite{Bekshaev2024,porras2023propagation,Porras_nano_2025}, which enhances the asymmetric propagation. Figure \ref{fig:fig3} shows the local frequency at each $x$, at different propagation distances. The spatial chirp represented by the antisymmetric black curve at $z=0$ becomes asymmetric, with a significant blueshift close to the pulse center, and a general redshift towards the pulse periphery. 

At the far field \eqref{eq:propagated_spect} becomes
\begin{equation}\label{eq:STOVfar}
\hat E(\omega,\theta) \propto\sqrt{-i}\,e^{-\frac{\theta^2}{\theta_0^2(\omega)}}\frac{1}{2^\ell} H_\ell \left(\frac{-i}{t_0}\partial_\omega\mp \frac{\theta}{\theta_0(\omega)}\right)\hat p(\omega)
\end{equation}
for $z\rightarrow\infty$ (and the same expression replacing $\sqrt{-i}\rightarrow \sqrt{i}$ and $\mp \rightarrow \pm$ for $z\rightarrow-\infty$), where $\theta = x/|z|$, and $\theta_0(\omega)=x_0/z_R(\omega) = 2c/(\omega x_0)$ is the divergence angle, and we have removed diffractive attenuation factors and the phase front curvature of radius $z$. They are plotted in the first and last columns of Figs. \ref{fig:fig1} and \ref{fig:fig2}, where the vertical axis is scaled to the divergence angle $\theta_{0,0} =x_0/z_{R,0}$ at $\omega_0$. The intensity patterns closely resemble those of the THL field of the quasi-monochromatic approximation. However, the real field exhibits a clear redshift towards the periphery, which is also observed in the triangle-shaped spatiospectrum, with no blueshift on axis, as confirmed by Fig. \ref{fig:fig3} (dotted green curve). Interestingly, the spatiospectral vortices, formed in the near field separately from the $\pi$-step lines, merge at the far field, with opposite TC at $z\rightarrow\pm\infty$.

\begin{figure*}
\includegraphics[width=0.76\linewidth]{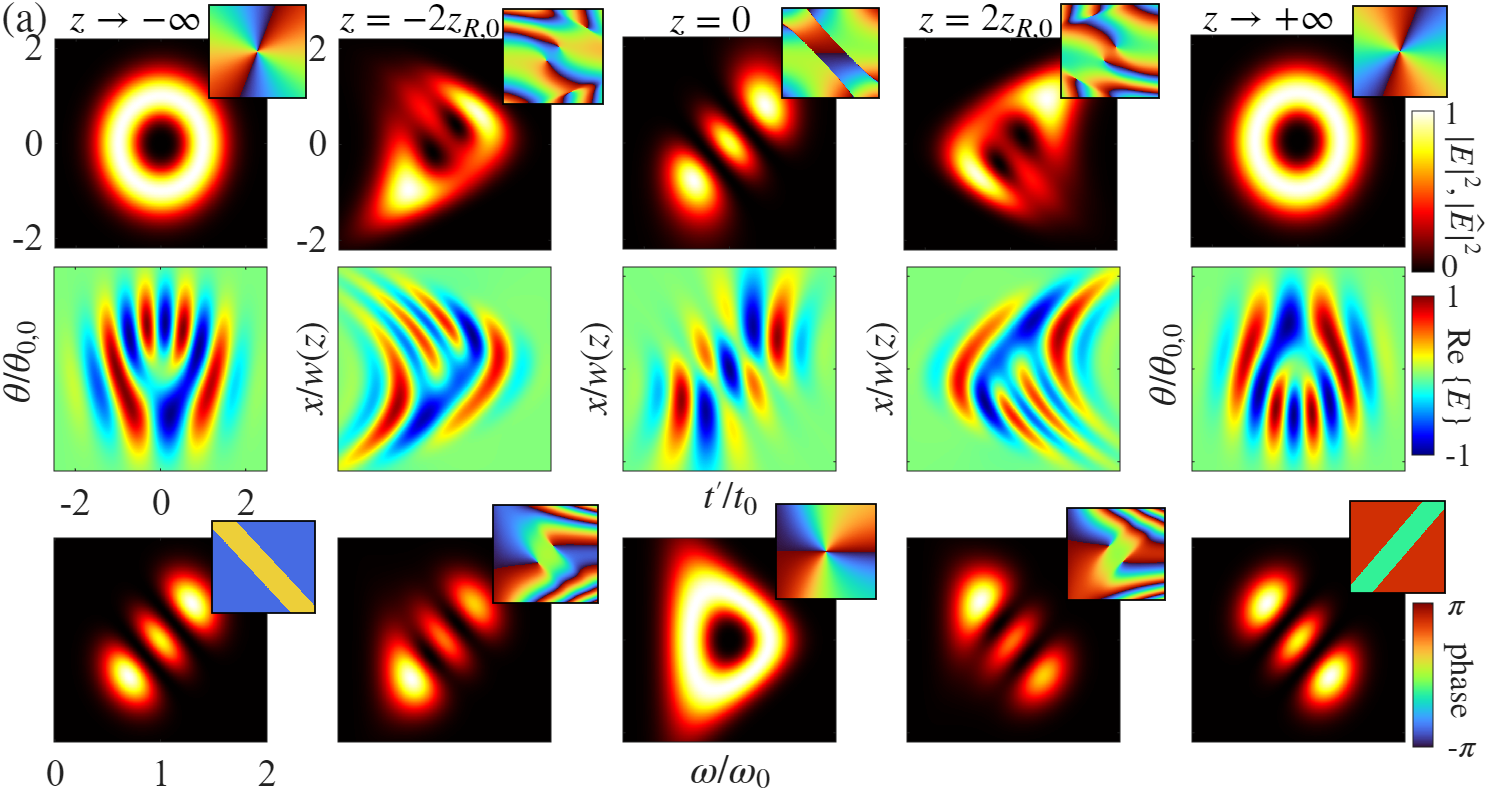}
\includegraphics[width=0.22\linewidth]{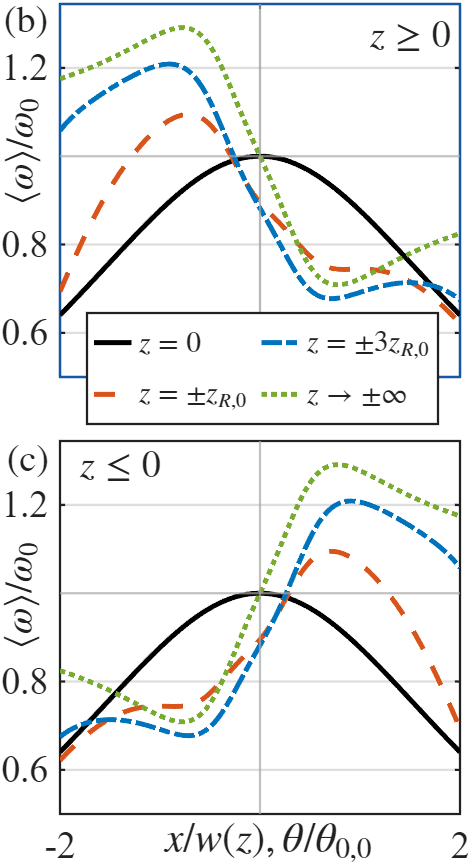}
\caption{\label{fig:fig4} (a) {\bf spatiotemporal and spatispectral propagation dynamics} of a single-cycle THL field with chromatic waist width $x_0(\omega) = x_0(\omega_0/\omega)$ and TC $+2$ from the incoming far field ($z \to -\infty$, left), across the focal region ($z = -2z_{R,0}, 0, 2z_{R,0}$), to the outgoing far field ($z \to +\infty$, right), plotted against normalized transverse coordinate $x/w(z)$ (near/intermediate field) or $\theta/\theta_{0}$ (far fields). Top row: normalized spatiotemporal intensity $|E|^2$ vs.\ $t'/t_0$, with upper-right insets displaying the carrier-demodulated envelope phase $\arg[E e^{i\omega_0 t'}]$. Middle row: normalized real electric field $\text{Re}\{E\}$. Bottom row: normalized spectral density $|\hat{E}|^2$ vs.\ $\omega/\omega_0$, with upper-right insets showing the spectral phase $\arg\hat{E}$. (b), (c) Normalized local mean frequency $\langle\omega\rangle/\omega_0$ across $x/w(z)$ or $\theta/\theta_{0}$ at $z = 0$ and positive distances ($z = z_{R,0}, 3z_{R,0}, +\infty$) in (b), and at $z = 0$ and negative distances ($z = -z_{R,0}, -3z_{R,0}, -\infty$) in (c), illustrating the transition from a symmetric peripheral redshift at $z=0$ to an antisymmetric spatial red chirp at $z \to +\infty$ and spatial blue chirp at $z \to -\infty$.}
\end{figure*}

Suppose we want to produce the STOV at the far field. We then place the preceding far field at $z=0$. As the divergence angle $\theta_0(\omega)=\theta_{0,0}(\omega_0/\omega)$ was inversely proportional to $\omega$, we do the same for the width at $z=0$, $x_0(\omega) =x_0(\omega_0/\omega)$. The  spatiospectral THL field with a peripheral redshift at $z=0$ is
\begin{equation}\label{eq:SSOV}
\hat E(\omega,x) = e^{-\frac{x^2}{x_0^2(\omega)}} \frac{1}{2^\ell} H_\ell\!\left(-i\frac{\partial_\omega}{t_0} \pm \frac{x}{x_0(\omega)}\right)\hat p(\omega).
\end{equation}
The triangle-shaped spectral density and spectral phase with TC $+2$, and the time-domain THL intensity, phase, and real field with peripheral redshift are shown in Fig.~\ref{fig:fig4} at $z=0$.  

Substituting~\eqref{eq:SSOV} into the Fresnel diffraction integral~\eqref{eq:Fresnel}, completing the square in the exponent with respect to $x'$, and applying the standard Gaussian-weighted Hermite integral identity 7.374.8 in Ref. \cite{Gradshteyn2007} directly yields the closed-form propagated spatiospectrum 
\begin{align}\label{eq:propagated_SSOV}
&\hat E(\omega,x,z) = \sqrt{\frac{-iz_R(\omega)}{q(\omega)}} e^{\frac{i\omega x^2}{2cq(\omega)}} \left(\frac{-i z_R(\omega)}{q(\omega)}\right)^{\ell/2} \nonumber\\
&\times \frac{1}{2^\ell} H_\ell\!\left[\sqrt{\frac{q(\omega)}{-iz_R(\omega)}}\left(-i\frac{\partial_\omega}{t_0} \pm \frac{-iz_R(\omega)}{q(\omega)}\frac{x}{x_0(\omega)}\right)\right]\hat p(\omega),
\end{align}
where $q(\omega) = z - iz_R(\omega)$ as before, but now $z_R(\omega)=\omega x_0^2(\omega)/(2c)$. Equation~(\ref{eq:propagated_SSOV}) is our second main result. Previous propagation formulas for THL fields with narrowband spectra are recovered by setting $\omega\simeq \omega_0$ and approximating all $\omega$-dependent quantities by their values at $\omega_0$, with the time-domain field~\eqref{eq:E_Fourier} directly recovered from \eqref{eq:propagated_SSOV} by simply replacing $\omega\rightarrow \omega_0$ and $-i\partial_\omega\rightarrow t'$ \cite{Porras_nano_2025}.

Figure~\ref{fig:fig4}(a) illustrates the propagation dynamics. At $z=0$, lower frequencies are placed at larger radii than higher frequencies [$x_0(\omega)\propto\omega^{-1}$], but higher frequencies diffract faster [$z_R(\omega) \propto \omega^{-1}$], producing a frequency-independent far-field divergence angle $\theta_{0,0} = x_0/z_{R,0}= 2c/(\omega_0 x_0)$, hence the STOVs with opposite TCs and the associated spatiospectral THL field at $z\rightarrow \pm \infty$ do not feature any residual peripheral redshift. Figures~\ref{fig:fig4}(b) and \ref{fig:fig4}(c) illustrate the change on propagation of the local frequency at different propagation distances, from the symmetric peripheral redshift at $z=0$ (solid black curves), passing through asymmetric frequency distribution with strong axial red shift, up to the antisymmetric spatial red chirp for $z\rightarrow +\infty$ and spatial blue chirp for $z\rightarrow -\infty$ (dotted green curves) characteristic of STOVs. Specifically, \eqref{eq:propagated_SSOV} reduces asymptotically to the spatiospectral THL field
\begin{equation}\label{eq:FF_SSOV_spect}
\hat E(\omega,\theta) \propto \sqrt{-i}\, e^{-\frac{\theta^2}{\theta_{0,0}^2}} \left(-i\frac{\partial_\omega}{t_0} \mp i\frac{\theta}{\theta_{0,0}}\right)^\ell \hat p(\omega),
\end{equation}
in the far field $z\rightarrow +\infty$ (replace $\sqrt{-i}\to\sqrt{i}$ and $\mp\to\pm$ for $z\to -\infty$), after factoring out the diffractive attenuation and spherical phase curvature. Applying the inverse Fourier transform~\eqref{eq:E_Fourier} directly yields the far-field STOV
\begin{equation}\label{eq:FF_SSOV_time}
E_f(t',\theta) \propto \sqrt{-i}e^{-\frac{\theta^2}{\theta_{0,0}^2}}\left(\frac{t'}{t_0} \mp i\frac{\theta}{\theta_{0,0}}\right)^\ell  p(t').
\end{equation}

\begin{figure}[t]
\includegraphics[width=8.4cm]{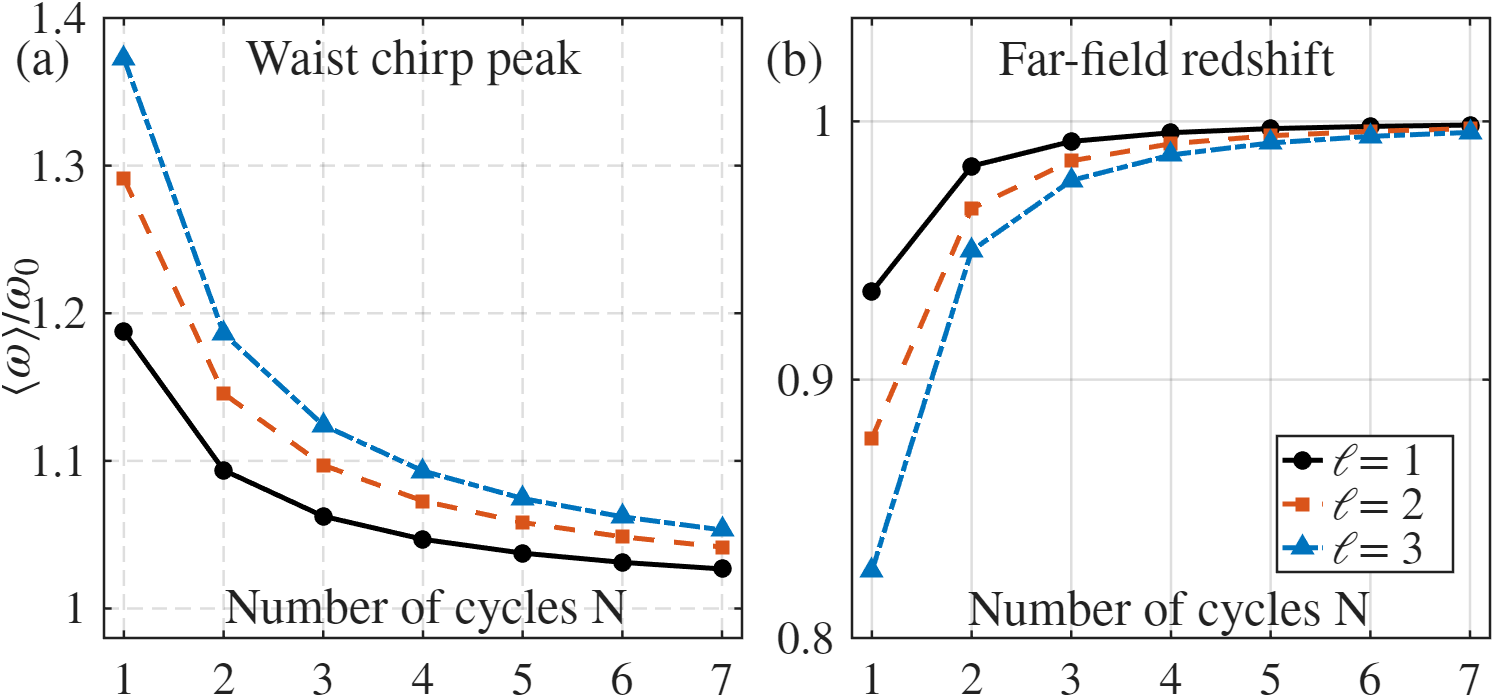}
\caption{\label{fig:fig5}Scaling of broadband STOV frequency shifts with the number of optical cycles $N$ (Gaussian duration $t_0=\text{FWHM} = N(2\pi/\omega_0)/\sqrt{2\ln (2)}$) for TCs $\ell = 1, 2, 3$. (a)  Maximum of local mean frequency of the antisymmetric transverse chirp at the waist ($z=0$). (b) Local mean frequency of the symmetric peripheral redshift in the far field evaluated at the characteristic ring divergence angle $\theta = \sqrt{\ell/2}\,\theta_{0}$.}
\end{figure}

For the case of the STOV at $z=0$ (Figs. \ref{fig:fig1} and \ref{fig:fig2}), Fig. \ref{fig:fig5} illustrates how the spatial chirp inherent to STOVs, and the peripheral redshift due to chromatic diffraction, and hence the propagation features peculiar to few-cycle STOVs, diminish as the pulse duration increases. If $N$ is the number of cycles, the maximum frequency associated with the blue spatial chirp (towards positive or negative $x$) decay to $\omega_0$ as $N^{-1}$, whereas the far-field peripheral redshift along the ring radius $\theta = \sqrt{\ell/2}\,\theta_{0,0}$ decays faster as $N^{-2}$.

In conclusion, we have derived closed-form analytical expressions governing the paraxial free-space propagation of broadband, few-cycle STOVs of arbitrary TC, as well as their dual THL fields. Although we have chosen the pulse shape $p(t')$ producing elliptical STOVs, \eqref{eq:propagated_spect}and~\eqref{eq:propagated_SSOV} hold for arbitrary $p(t')$. Beyond narrowband models, our formulation captures pulse-front curvature. The intrinsic, antisymmetric transverse chirp of STOVs produces transversely asymmetric propagation, intermediate axial red/blue shifts, and their interplay with peripheral redshifts from chromatic diffraction.

Chromatic diffraction breaks the narrowband twofold duality whereby STOVs and THL fields are simultaneous Fourier pairs in space and time, splitting them into four distinct wave-packet families: STOVs and THL fields with and without peripheral redshifts. While a standard STOV diffracts into a THL field with a symmetric peripheral redshift, launching a THL field with an inversely frequency-dependent waist width regenerates a clean STOV in the far field. Accounting for these propagation effects provides a theoretical basis for applications of few-cycle STOVs in ultrafast linear and nonlinear optics.

\smallskip

\section*{Acknowledgment} The author acknowledges financial support from the Spanish Ministerio de Ciencia, Innovación y Universidades, Gobierno de España, under Contract No. PID2025-169574NB-C22.

% Bibliography
\bibliography{bibliography}

\end{document}